\documentclass{article}
\usepackage[utf8]{inputenc}
\usepackage{amsthm,amsmath,amssymb}
\usepackage[
  backend=biber,
  style=ieee,
  citestyle=numeric-comp,
  maxbibnames=4,
  sorting=none,
  sortcites=true
]{biblatex}
\usepackage{graphicx}
\usepackage{authblk,setspace}
\usepackage{lscape}
\usepackage{xcolor}
\usepackage[shortlabels]{enumitem}
\usepackage[a4paper, total={6in, 8in}]{geometry}

\title{Short-term endpoints in adaptive platform trial designs: Where do we stand?}
\author[1]{Aritra Mukherjee}
\author[1]{James M. S. Wason}

\affil[1]{Population Health Sciences Institute, Newcastle University}

\date{}

\begin{document}
\onehalfspacing

\maketitle

\begin{abstract}

\textbf{Background:} Multi-arm multi-stage (MAMS) platform trials enable the evaluation of multiple interventions within a single trial infrastructure, allowing ineffective treatments to be discontinued and promising treatments to progress. However, long-term primary endpoints can delay interim analyses and adaptive decisions. Short-term endpoints may provide earlier information to guide adaptations while long-term outcomes accrue. We reviewed the methodological literature on short-term endpoints in adaptive designs, their implementation in practice, and opportunities for their use in platform trials with long-term primary outcomes.

\textbf{Methods:} We reviewed methodological approaches for incorporating short-term endpoints into adaptive trial designs and examined their implementation across MAMS platform trials. We characterised trial design, disease area, statistical framework, primary endpoint follow-up and reported use of short-term endpoints.

\textbf{Results:} Methodological developments have expanded from using short-term endpoints to support sequential testing towards more flexible adaptive decisions, including early stopping, treatment-arm discontinuation, treatment selection, sample-size modification and response-adaptive randomisation.  Importantly, an endpoint may inform an interim decision without meeting the requirements for a validated surrogate of the primary outcome.
We identified 78 MAMS platforms, predominantly in Phase II, oncology and COVID-19. More than half (56.4\%) had long-term primary endpoints, defined as requiring over 60 days of follow-up. Despite the delays, only approximately 18\% of platforms with long-term primary endpoints explicitly reported using short-term endpoints, while more than 60\% reported no use. Notably, over half collected earlier outcome data that could potentially have informed interim decisions.

\textbf{Conclusions:} Short-term endpoints offer opportunities to accelerate adaptive decision-making and improve trial efficiency but remain underutilised in MAMS platform trials. Further methodological research and transparent reporting are needed to establish when and how they can reliably inform adaptive decisions while maintaining statistical validity.

\end{abstract}

\section{Introduction}

Platform trials are a class of clinical trial designs in which several interventions can be tested at the same time against a shared control group under a single overarching master protocol \cite{Park2020,Angus2019,Woodcock2017,Saville2016,Bennett2020,,Koenig2024,Pitre2023}. 
In many cases, these trials build on adaptive design principles and are effectively an extension of multi-arm multi-stage designs. 
With platform trials, multiple treatment arms can be evaluated simultaneously as they become available and repeated interim analyses can be incorporated at different stages of the trial to allow early dropping of less promising arms. 
A distinguishing feature of platform trials is their added flexibility, including the ability to introduce new experimental arms and to modify the control arm while the trial is ongoing. 
Under one master protocol, platform trials enable the continuous evaluation of multiple interventions using shared infrastructure and harmonized procedures reducing the administrative time required to set up new trials each time a new treatment is available \cite{Roustit2023}.

Compared with conventional clinical trial designs platform trials provide distinct advantages. 
Rather than being primarily intervention-focused, platform trials are more disease-focused, as they support the efficient and ongoing assessment of multiple treatments and allow findings to be adapted in response to both internal trial results and external scientific developments. 
As a result of the flexibility they offer, in recent years platform trials have been gaining popularity in academic as well as industrial trials \cite{Noor2022}.

A major challenge in the design of clinical trials with long-term primary outcomes is that the information required to evaluate the primary endpoint may not be immediately available post recruitment for the interim analysis.
This is particularly relevant for adaptive trials where the choice is between pausing the trial for recruitment while we await treatment outcome prolonging trial duration; or continue recruitment, leading to a set of pipeline participants who do not contribute to the interim analysis, nor benefit from it either. 
Therefore, these pipeline participants do not get much benefit of the planned trial adaptation \cite{Wason2019,Mukherjee2022Neuro,Mukherjee2022Simon,Mukherjee2025GSD,Mukherjee2025MAMS,Mukherjee2026SSR,Mukherjee2026Platform}. 
It was observed that when the time to observe the primary outcome exceeds one-third of the total recruitment period, more than 50\% of the expected efficiency gain is lost in a multi-arm multi-stage design.
The outcome length cut-off for a two-arm group sequential design was a quarter of the total recruitment period to gain any benefit of the early stopping.
Therefore, a long-term treatment outcome can be harmful to the design's expected efficiency gains.
One approach to address this delayed availability of information is to collect an additional short-term endpoint, correlated with the eventual primary outcome but observed relatively earlier.
Such an endpoint can then provide information for interim decision-making without necessarily replacing the long-term primary endpoint for the final confirmatory analysis. 
This can be a sensible and practical solution that can be used in platform trials with a long-term primary outcome.
For example, consider the STAMPEDE trial, which had overall survival as its definitive primary outcome but used failure-free survival at interim analyses to decide whether arms should be dropped \cite{James2017}.
While several studies have explored this problem and proposed different solutions based on the short-term endpoint in adaptive and platform designs, we are not aware of a clear consolidation of the available approaches based on the  type of adaptation.
Therefore, in this review paper, we provide a detailed description of the existing methodology to address the issue of long-term endpoint in platform trials.
We also conduct a review to identify if and how these proposed methodology have been implemented in practice.
Note that, the methodological objective of this study is not to establish the short-term endpoint as a surrogate for the primary endpoint, but rather to exploit its earlier availability to make adaptive decisions more efficiently.

\section{Surrogate, intermediate and short-term endpoints}

The delayed availability of the primary endpoint in clinical trials has motivated the use of endpoints that can be assessed earlier in the course of follow-up, often referred to as short-term, early, intermediate, or surrogate endpoints. 
Although these terms are sometimes used interchangeably, they describe different characteristics of an endpoint and should be distinguished.
Therefore, before we begin the discussion, this section aims to provide a clear distinction between surrogate and short-term or intermediate endpoints.

\begin{itemize}

    \item \textbf{Short-term or intermediate endpoint:}\\
    A short-term or intermediate endpoint can be understood primarily in temporal terms, it is an outcome that becomes observable or reaches a sufficient level of information substantially earlier than the long-term outcome of primary interest. 
    Its principal value in an adaptive trial is therefore its timeliness. 
    For example, in a trial in which overall survival is the primary endpoint, a measure of progression-free survival at an earlier time point may provide information for an interim decision before sufficient deaths have occurred. 
    Importantly, the use of a short-term endpoint does not require that it be a substitute for the long-term clinical outcome. 
    It may instead provide additional information to guide treatment selection, early stopping, sample-size adaptation, or other interim decisions, while the long-term endpoint remains the basis for the final assessment of treatment benefit.
    
    \item \textbf{Surrogate Endpoints:} \\
    In contrast, the defining characteristic of a surrogate endpoint is not its timing but its role as a substitute for the treatment effect on the outcome of ultimate clinical interest. 
    Ciani et al. \cite{Ciani2023} define surrogate endpoints within a framework in which the target outcomes are those of ultimate interest, such as outcomes reflecting how patients feel, function, or survive. 
    As per the definition by FDA, a surrogate marker is a measurement that replaces a primary outcome and is expected to predict the effect of a treatment \cite{DeGruttola2001,Prentice1989, FDA}.
    Thus, surrogacy represents a stronger claim than simply demonstrating that an endpoint is measured earlier or is statistically associated with the target outcome.
\end{itemize}

Therefore, an endpoint can be short-term without being a surrogate.
For example, an early measure of tumour response may be available several weeks after treatment and may be strongly associated with subsequent survival, but this alone does not establish that treatment effects on tumour response reliably predict treatment effects on survival. 
Conversely, an endpoint may function as a surrogate even when it is not particularly short-term in absolute terms, provided that it can validly substitute for the target outcome in the context of the trial. 
The temporal relationship between endpoints and the validity of substitution are therefore conceptually distinct properties.

For adaptive trial design, this distinction is particularly relevant. 
The methodological motivation for incorporating a short-term endpoint is often the availability of earlier information rather than the intention to replace the primary clinical outcome. 
A short-term endpoint may therefore be used as an auxiliary endpoint for interim decision-making, with the long-term target outcome retained for the final confirmatory analysis. 
This use should not necessarily be interpreted as an assertion that the short-term endpoint is a validated surrogate. 
Rather, its usefulness depends on whether the information it provides sufficiently early is predictive of, or informative about, the treatment effect relevant to the long-term outcome.
To be useful for guiding interim decisions, for example, stopping early for futility, an intermediate outcome would need strong negative predictive value (i.e. there is a low probability that an intervention with no treatment effect on the intermediate would have a treatment effect on the definitive).
In contrast, a surrogate outcome would have both strong positive and negative predictive values validated through multiple studies.

\section{Use of short-term endpoints in adaptive trial designs}

The methodological literature has explored the use of short term endpoints to take interim decisions across several classes of adaptive designs. 
These applications can broadly be classified according to the type of adaptation for which short-term information is used: interim testing and stopping, treatment dropping and selection, sample-size adaptation, or response-adaptive randomisation.

\subsection{Group sequential designs and earlier developments}

An early contribution to the use of short-term information in sequential designs was made by Cook and Farewell (1996) \cite{Cook1996}. 
They considered group-sequential trials with survival outcomes in which information from an earlier endpoint could be combined with information from the primary endpoint at an interim analysis. 
Their approach constructed a global test statistic based on a weighted combination of score statistics corresponding to the short-term and long-term endpoints. 
The weights reflect the relative contribution of information from the two endpoints and their association with one another. 
The approach therefore provides a framework in which an earlier outcome can contribute to sequential testing when the primary survival endpoint is not yet sufficiently mature.

The motivation underlying this approach has subsequently been developed in several directions. 
In time-to-event trials, Xia et al. \cite{Xia2019} proposed a non-parametric group-sequential method that uses repeated and overlapping follow-up windows. 
Rather than considering the short-term endpoint as a single isolated measurement, their approach reformulates the time-to-event outcome as repeated short-term longitudinal outcomes subject to censoring. 
The methodology accounts simultaneously for the censored nature of these observations and the correlation between repeated measurements from the same individual. 
This allows information accumulated over successive short-term follow-up periods to contribute to interim decision-making.

For binary outcomes, Niewczas et al. \cite{Niewczas2019} developed methodology for incorporating short-term intermediate outcomes into group-sequential designs. 
Their two-stage design allows an interim decision to be based on short-term information, including a futility decision based on conditional power. 
The methodology was also considered in the context of sample-size re-estimation, demonstrating that the information from an early endpoint can be used not only to determine whether a trial should continue but also to determine how much additional information should be collected.

These developments illustrate the first major function of short-term endpoints in adaptive trials: providing information for an interim decision before sufficient information on the primary endpoint is available. 
The benefit is potentially greatest when the short-term endpoint is observed considerably earlier than the primary endpoint and is strongly associated with the eventual treatment effect. 
However, incorporating the additional information requires appropriate consideration of the dependence between endpoints and the resulting effect on the type I error rate.

\subsection{Treatment dropping and treatment selection}

A second major application is the use of short-term endpoints to select treatments for continued evaluation. 
This is particularly relevant to multi-arm multi-stage (MAMS) and seamless phase II/III designs, where several experimental treatments may be evaluated initially but only a subset are intended to proceed to the later stage of the trial.

In a conventional MAMS design, treatment dropping may be based on interim information from the primary endpoint. 
However, when the primary endpoint is long-term, waiting for sufficient primary endpoint events before dropping treatments can substantially delay the adaptation \cite{Mukherjee2025MAMS}. 
Short-term endpoints provide an opportunity to make this decision earlier. 
The endpoint may therefore function as an early treatment-selection criterion, rather than as a replacement for the final clinical outcome.

This principle was developed in the context of seamless phase II/III designs by Todd and Stallard \cite{Todd2005}. 
Their approach combines an initial treatment-selection stage with subsequent confirmatory evaluation, allowing an earlier endpoint to contribute to the decision regarding which treatment should be carried forward. 
Stallard \cite{Stallard2010} subsequently developed a confirmatory seamless phase II/III design in which short-term endpoint information is incorporated into treatment selection at an interim analysis. 
The design modifies the conventional group-sequential boundaries to maintain strong control of the familywise type I error rate while allowing both short-term and available long-term information to contribute to the selection decision.

An alternative strategy was proposed by Friede et al. \cite{Friede2011}, in which treatment selection at the interim analysis is based solely on the short-term endpoint. 
The long-term endpoint is then used for the final analysis. This creates a clear separation between the two roles of the endpoints: the short-term endpoint is used for the adaptive selection decision, whereas the long-term endpoint remains the basis for confirmatory inference.

The two approaches represent an important methodological distinction. 
In the first, short- and long-term information may be combined when selecting the treatment to continue; in the second, selection is deliberately based only on the short-term endpoint. 
Kunz et al. \cite{Kunz2015} compared these approaches and demonstrated that their relative performance depends on the relationship between treatment effects on the short- and long-term endpoints. 
In particular, when the short-term endpoint provides a strong indication of the eventual treatment effect, using it for early selection can substantially improve efficiency. 
Conversely, weak correspondence between short- and long-term treatment effects limits the benefit of early selection.

Further methodological work has considered the implications of allowing treatment-selection rules to be flexible or data-dependent.
Stallard et al. \cite{Stallard2015} developed methodology to preserve type I error control when the treatment-selection rule is not necessarily specified in advance. 
This is important because the use of short-term information creates additional opportunities for adaptive decision-making, and unrestricted flexibility in how that information is used can otherwise compromise the validity of the final confirmatory analysis.
Here, the principal objective is not necessarily to establish whether the trial has achieved its final objective, but rather to identify which treatment(s) should receive further investigation. 
The long-term endpoint can subsequently provide the definitive assessment of treatment benefit.

\subsection{Sample-size adaptation}

Short-term endpoints can also be used to inform the amount of information required in a subsequent stage of the trial. 
This is particularly attractive when uncertainty about the relationship between the observed treatment effect and the eventual primary endpoint makes the original sample-size calculation unreliable.

Niewczas et al. \cite{Niewczas2019}, for example, considered the use of short-term intermediate outcomes in conjunction with conditional-power-based futility decisions and sample-size re-estimation. 
At the interim analysis, the short-term outcome provides information about the likely magnitude of the eventual treatment effect. 
This information can then be used to determine whether the planned sample size remains appropriate or whether additional participants are required.

The potential advantage is that sample-size adaptation can respond to accumulating evidence without requiring the trial to wait until the long-term endpoint has matured. 
However, this approach also highlights the distinction between prediction and substitution. 
The short-term endpoint does not need to be a perfect surrogate for the primary endpoint; rather, it needs to provide sufficiently useful information about the quantity that determines the required final sample size. 
The strength of the association between the short- and long-term treatment effects is therefore a key determinant of the efficiency of the adaptation.

\subsection{Response-adaptive randomisation}

A further application is response-adaptive randomisation (RAR), in which accumulating outcome information is used to modify the probabilities with which future participants are allocated to competing treatments. 
Nowacki et al. \cite{Nowacki2017} investigated the use of both short- and long-term responses for response-adaptive randomisation in trials with survival outcomes. 
Within a Bayesian framework, they proposed a weighted combination of information from the short-term and long-term outcomes, referred to as the `surrogate-primary'' or `S-P replacement'' algorithm, to update the treatment allocation probabilities. 
The motivation is that short-term outcomes are available for a greater proportion of participants at an earlier stage, whereas long-term survival information accumulates more slowly.

Their results suggested that incorporating short-term information can reduce variability in the estimated treatment allocation probabilities and allow the allocation mechanism to stabilise more rapidly than standard RAR approaches based primarily on long-term outcomes. 
This illustrates another potential role for short-term endpoints: rather than determining whether a treatment should be selected or dropped, they can provide an early signal that influences the allocation of future participants.

However, the consequences of using short-term outcomes in RAR differ from those in group-sequential designs. 
In RAR, an inaccurate early signal can influence the allocation of multiple subsequent participants. 
Consequently, the utility of the short-term endpoint depends not only on its statistical association with the long-term endpoint but also on how aggressively the allocation probabilities respond to the accumulating information.

\section{Methodological development of short-term endpoint in Platform trials}

One of the significant platform trials that used a short term endpoint for treatment dropping is the STAMPEDE trial. The methodology has been developed and well documented by Bratton et al. and Royston et al. \cite{Bratton2016,Royston2011}.

Royston et al. \cite{Royston2011} developed multi-arm multi-stage platform (MAMS) designs in which a short term intermediate outcome is used at interim stages to eliminate poorly performing treatments before sufficient follow-up has accrued for the definitive outcome. 

In their framework, multiple experimental treatments are compared with a common control at a series of interim analyses. 
At each stage, an experimental arm is dropped if its estimated treatment effect on the intermediate outcome fails to meet a prespecified threshold; treatments that satisfy the criterion continue to subsequent stages and are ultimately evaluated using the definitive outcome. 
The authors extended earlier two-stage designs to an arbitrary number of stages and derived the timing of interim analyses, significance levels and power of the resulting design, with operating characteristics assessed through simulation. 
In the time-to-event setting, the intermediate outcome is typically observed earlier and more frequently than the definitive outcome, allowing treatment selection to occur substantially earlier than would be possible using the definitive endpoint alone. \cite{Royston2011} 
The approach was illustrated using the STAMPEDE trial, where failure-free survival was used for interim treatment selection and overall survival as the definitive outcome.

An important feature of the Royston et al. framework is again that the intermediate outcome is not required to be a surrogate for the definitive outcome. 
Bratton et al. \cite{Bratton2016} subsequently examined the statistical consequences of this approach when the intermediate outcome \(I\) and definitive outcome \(D\) differ. 
They derived the pairwise error rate (PWER), defined as the probability of recommending an ineffective treatment, and the familywise error rate (FWER), defined as the probability of recommending at least one ineffective treatment across the experimental arms. 
Their methodology evaluates these error rates as a function of the treatment effect on the intermediate outcome and identifies the maximum error rate that can arise when treatment selection is based on \(I\), while final recommendations are based on \(D\). 
They showed that, when the treatment effects on the two outcomes differ, the usual type I error calculations can be insufficient to guarantee strong control. 
They therefore proposed setting the final-stage significance level appropriately to control the PWER and FWER under the worst-case relationship between the intermediate and definitive treatment effects.

Together, these studies illustrate the early developments of application of short-term endpoints in adaptive platform designs, where an earlier endpoint can be used as a screening or treatment-selection criterion, while the long-term endpoint is retained for the final assessment of clinical benefit. 
The methodological advantage arises from the greater timeliness of the intermediate outcome rather than from formal surrogate validity. 
At the same time, because the intermediate endpoint determines which treatments reach the final stage, its relationship with the definitive endpoint directly affects the operating characteristics of the design. 
Thus, the use of a short-term endpoint can accelerate treatment evaluation and reduce recruitment to poorly performing arms, but requires appropriate design and error-rate considerations to ensure that the adaptive selection process does not compromise the validity of the final confirmatory inference.

\section{A review of adaptive platform trials using short-term endpoints in the past few decades}

In order to observe the extent to which the proposed methodology is actually implemented in practice, we conducted a review of the multi-arm multi-stage platform trials that has been designed and/or conducted over the last decades.
In particular, we extracted data to understand how often intermediate endpoints have been used in platform trials and what statistical methods have been used to analyse them.

\subsection{Search criteria and data extraction}

Studies were identified through three sources: ClinicalTrials.gov, PubMed, and previously published systematic reviews. 
The initial search identified 944 records, comprising 72 studies from ClinicalTrials.gov, 708 papers from PubMed, and 164 studies from other systematic reviews. 
The exact search criteria used for Clinical trials.gov was ``AREA[BasicSearch](platform trial, master protocol)". 
Since many platform trials do not indicate so in their names, we further extracted data from Pubmed for papers that reported results/protocols for platform trials.
Papers were extracted from Pubmed using the the following search criteria on 
`` ( ``platform trial*" OR ``adaptive platform trial*" OR ``platform stud*" OR ``master protocol*" OR ``master-protocol*" OR ``common protocol*" OR ``common master protocol*" OR ``adaptive trial*" OR ``perpetual trial*" OR ``multi-arm multi-stage" OR ``multi-arm multistage" OR ``MAMS" )". 
The results included all records with the following criteria: in the last 10 years, Adaptive Clinical Trial, Clinical Study, Clinical Trial, Clinical Trial Protocol, Clinical Trial, Phase I, Clinical Trial, Phase II, Clinical Trial, Phase III, Clinical Trial, Phase IV, Clinical Trial, Veterinary, Controlled Clinical Trial, Equivalence Trial, Multicenter Study, Pragmatic Clinical Trial, Randomized Controlled Trial, Randomized Controlled Trial, Veterinary and excluded any preprints.
This included multiple publications that arose from the same trial.
The corresponding trial name and identifiers were extracted for all these papers from either their abstracts or full-texts wherever applicable to avoid duplication in the later stages.

Following screening against the initially eligibility criteria of being a master protocol, 560 records were excluded in total. 
These comprised of 20 records identified through ClinicalTrials.gov, which were predominantly two-arm randomised controlled trials (RCTs), observational study platforms, or digital platforms. 
These records had been captured in the database primarily because the term ‘platform’ appeared in their titles or descriptions. 
A further 474 records identified through PubMed, comprising two-arm RCTs, observational study platforms, and meta-analyses, were removed. 
Finally, 66 records were from systematic reviews, which were disregarded as they did not meet the definition of a master protocol. 
These included multi-arm, multi-stage (MAMS) designs that did not fulfil the criteria for classification as platform or master protocol trials. 
The remaining 384 master protocols were consolidated into a pooled dataset with their identifiers, trial names and corresponding websites and protocol papers to extract information from.

Duplicates were subsequently identified and removed using trial names and/or unique trial identifiers, including ClinicalTrials.gov NCT numbers, International Standard Randomised Controlled Trial Number (ISRCTN) identifiers and ACTRN identifiers wherever applicable. 
Following de-duplication, 214 unique trials remained for further analysis. 
These trials were classified into four categories according to their design: trial platforms with sub-studies or factorial multi-arm multi-stage (MAMS) type platforms, MAMS platform trials, umbrella and basket trials, and other trials, which include adaptive designs (e.g. seamless designs, RAR, MAMS etc), master protocols with one/multiple observational studies followed by subsequent trials, and cluster randomised platform trials (CRTs) for example.
The following section reports results from MAMS platform studies dataset $(n=78)$.

\begin{landscape}
\begin{figure}
    \centering
    \includegraphics[width=1.2\linewidth]{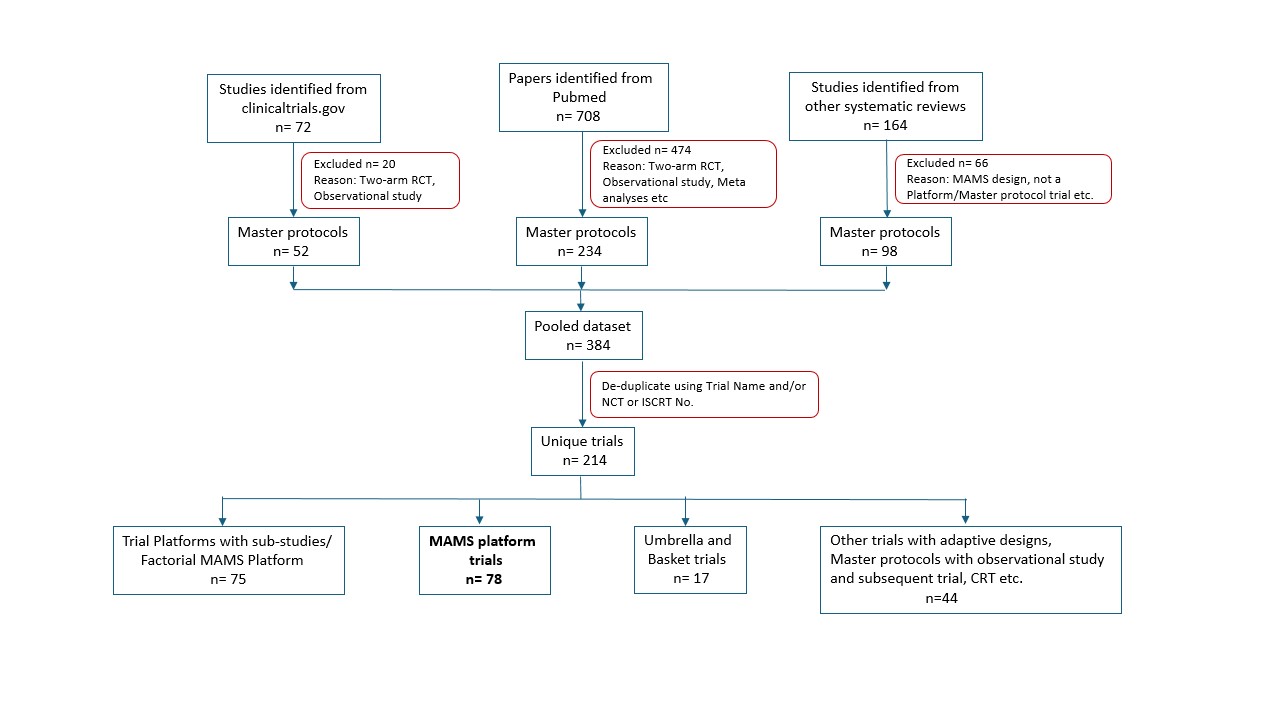}
    \caption{Search strategy and inclusion of multi-arm multi-stage (MAMS) platform trials. This flow diagram represents the search criteria and results for MAMS platform trials identified and eligible for inclusion in this review. }
    \label{fig:Flow_diagram}
\end{figure}
\end{landscape}

\subsection{Primary findings}

Across the 78 identified multi-arm multi-stage (MAMS) platforms, Phase II was the most common trial phase, accounting for 22 (28.2\%) platforms, followed by Phase III (16, 20.5\%) and Phase II/III (15, 19.2\%). Phase I, Phase I/II, and Phase IV accounted for 1 (1.3\%), 5 (6.4\%), and 7 (9.0\%) platforms, respectively, while phase information was unavailable for 12 (15.4\%) platforms. 
Regarding disease area, cancer was the most frequently investigated condition which included different types of cancer, representing 30 (38.5\%) platforms, closely followed by COVID-19 (25, 32.1\%) and other disease areas (22, 28.2\%). 
Among other disease areas, we observed platform trials were primarily in infectious disease conditions like Pneumonia, Ebola, HIV, Pulmonary Tuberculosis, etc.
The application of platform trials remains limited in chronic disease conditions.
The only examples We could identify were in neuro-degenerative disorders like Motor Neurone Disease or preclinical Alzheimer. 
Only one platform (1.3\%) had no available disease-area information. 

In terms of sponsorship, 60 (76.9\%) platforms were supported by government, academic, or charity funding, whereas 14 (17.9\%) were industry-sponsored. One platform (1.3\%) involved both industry and non-industry sponsors, and sponsorship information was unavailable for three (3.8\%) platforms. These findings indicate that MAMS platforms in the identified sample were predominantly associated with Phase II development, cancer and COVID-19 research, and non-industry sponsorship. These findings are tabulated in Table \ref{tab:mams_platform}

Regarding statistical methodology, Bayesian methods were predominantly used in 36 (46.2\%) platforms, compared with 32 (41.0\%) using frequentist methods; the analytical approach was unavailable for 10 (12.8\%) platforms. 
Long-term endpoints, defined in this study as endpoints with a follow-up period exceeding 60 days, were used in 44 (56.4\%) platforms, while 32 (41.0\%) platform trials had their primary outcome almost immediately available.
This information was unavailable for two (2.6\%). 
Thus, long-term endpoints were used in the majority (more than half) of the identified platforms, providing the basis for further investigation of short-term endpoint use among these 44 platforms. 

Among the 44 trials with long-term endpoints, Phase II trials again were the most common, accounting for 16 (36.3\%) trials, followed by Phase III trials with 9 (20.5\%) and Phase II/III trials with 9 (20.5\%). Phase I, Phase IV, and Phase I/II trials accounted for 1 (2.3\%), 2 (4.5\%), and 2 (4.5\%) trials, respectively.
Phase information was unavailable for 5 (11.4\%) trials among these trials using long-term primary outcome. 
Regarding disease area, cancer remained the predominant condition as one would have expected, representing 28 (63.6\%) trials, whereas 12 (27.3\%) focused on other disease areas. 
Four trials (9.1\%) addressed COVID-19, including two involving long COVID. 
Among these trials, frequentist methods were primarily used in 24 (54.5\%) trials, making them more common than Bayesian methods, which were used in 15 (34.1\%) trials.


In general, the time to observe a primary outcome in these MAMS platform trials was 363.19 days or approximately 1 year on average with a median time of 90 days. 
For trials with long term primary outcomes, the mean and median time to observe the primary outcome were 618 days (approx. 21 months) and 392 days (approx. 13 months) respectively.
Among the 44 trials with long-term outcomes, 17 had time-to-event type outcomes and 19 had binary outcome like overall response rates or some kind of success rates.
The remaining 8 used continuous outcomes either collected repeatedly in regular intervals or twice, at the baseline and end of the study.

With respect to the use of intermediate endpoints at interim analyses (i.e., endpoints distinct from the trial's primary long-term endpoint), only 8 trials (18.2\%) reported using such endpoints, of which 6 employed frequentist methods.
In contrast, 27 trials (61.4\%) did not use any short-term endpoint.
We could not find this information for the remaining 9 (20.4\%) trials. 
Furthermore, 24 trials (54.5\%) were identified as having the potential to use short-term endpoints.
These trials collected data at earlier time points for either the primary endpoint or secondary endpoints with potential predictive value, such as biological markers or progression-free survival (PFS). 
These endpoints could potentially have served as intermediate outcomes to inform interim decision-making before the primary endpoint data became available.
These findings strongly suggest that although most trials with long-term endpoints did not use short-term endpoints to make decisions at interim analyses, more than half were considered to have the potential to incorporate them. 
This highlights a possible opportunity to improve trial efficiency by using short-term endpoints where appropriate, provided that these endpoints are available, clinically meaningful and adequately validated as surrogates for longer-term outcomes.

Regarding the methodology used to inform interim analyses, we conducted an extensive review of the information available in trial registries and protocol publications. 
We found that the statistical methods and decision rules governing interim analyses were generally not explicitly specified in the available protocols. 
Instead, several protocols indicated that the platform trial design could evolve over time, with specific decision rules to be detailed in treatment-specific appendices, which were not always publicly available.
When short-term endpoints were being used, it was primarily used for early stopping for futility to inform decisions about the continuation of individual treatment arms.
Furthermore, identifying the specific statistical methods employed in these interim analyses and obtaining appropriate supporting citations proved challenging, as the trial registries rarely provided references to publications describing the underlying statistical methodologies.

\begin{table}[htbp]
\centering
\caption{Characteristics of the 78 identified MAMS platforms}
\label{tab:mams_platform}
\begin{tabular}{lrr}
\hline
\textbf{Characteristic} & \textbf{Count} & \textbf{Percentage (\%)} \\
\hline
\multicolumn{3}{l}{\textbf{Phase}} \\
\quad\quad\quad I      & 1  & 1.3 \\
\quad\quad\quad I/II   & 5  & 6.4 \\
\quad\quad\quad II     & 22 & 28.2 \\
\quad\quad\quad II/III & 15 & 19.2 \\
\quad\quad\quad III    & 16 & 20.5 \\
\quad\quad\quad IV     & 7  & 9.0 \\
\quad\quad\quad NA     & 12 & 15.4 \\
\hline
\multicolumn{3}{l}{\textbf{Disease area}} \\
\quad\quad\quad Cancer & 30 & 38.5 \\
\quad\quad\quad COVID  & 25 & 32.1 \\
\quad\quad\quad Other  & 22 & 28.2 \\
\quad\quad\quad Not Available     & 1  & 1.3 \\
\hline
\multicolumn{3}{l}{\textbf{Sponsor}} \\
\quad\quad\quad Industry                  & 14 & 17.9 \\
\quad\quad\quad Government/Academic/Charity & 60 & 76.9 \\
\quad\quad\quad Both                     & 1  & 1.3 \\
\quad\quad\quad Not Available                       & 3  & 3.8 \\
\hline
\multicolumn{3}{l}{\textbf{Analysis method}} \\
\quad\quad\quad Frequentist & 32 & 41.0 \\
\quad\quad\quad Bayesian    & 36 & 46.2 \\
\quad\quad\quad Not Available          & 10 & 12.8 \\
\hline
\multicolumn{3}{l}{\textbf{Had long-term endpoints (>30 days)}} \\
\quad\quad\quad Yes & 44 & 56.4 \\
\quad\quad\quad No  & 32 & 41.0 \\
\quad\quad\quad Not Available  & 2  & 2.6 \\
\hline
\end{tabular}
\end{table}

\begin{table}[htbp]
\centering
\caption{Characteristics of trials with long-term endpoints}
\label{tab:longterm_trials}
\begin{tabular}{lccc}
\hline
\textbf{Characteristic} & \textbf{Count} & \textbf{Percentage (\%)}  \\
\hline
\multicolumn{4}{l}{\textbf{Phase}} \\
\quad\quad\quad Phase 1   & 1  & 2.3   \\
\quad\quad\quad Phase 1/2 & 2  & 4.5   \\
\quad\quad\quad Phase 2   & 16 & 36.3  \\
\quad\quad\quad Phase 2/3 & 9  & 20.5  \\
\quad\quad\quad Phase 3   & 9 & 20.5  \\
\quad\quad\quad Phase 4   & 2  & 4.5   \\
\quad\quad\quad Not Available & 5 & 11.4  \\
\hline
\multicolumn{4}{l}{\textbf{Disease area}} \\
\quad\quad\quad Cancer & 28 & 63.6  \\
\quad\quad\quad COVID  & 4  & 9.1   \\
\quad\quad\quad Other  & 12 & 27.3  \\
\hline
\multicolumn{4}{l}{\textbf{Analysis method}} \\
\quad\quad\quad Frequentist    & 24 & 54.5 \\
\quad\quad\quad Bayesian       & 15 & 34.1 \\
\quad\quad\quad Not Available  & 5  & 11.4 \\
\hline
\multicolumn{4}{l}{\textbf{Used a short-term endpoint}} \\
\quad\quad\quad Yes & 8  & 18.2  \\
\quad\quad\quad No  & 27 & 61.4  \\
\quad\quad\quad Not Available & 9 & 20.4  \\
\hline
\multicolumn{4}{l}{\textbf{Potential to use a short-term endpoint}} \\
\quad\quad\quad Yes & 24 & 54.5  \\
\hline
\end{tabular}
\end{table}

\section{Discussion}

Multi-arm multi-stage (MAMS) platform trials offer an efficient framework for evaluating multiple interventions within a single trial infrastructure, allowing ineffective treatments to be discontinued and promising treatments to progress as evidence accumulates. 
However, when primary endpoints require a long time to observe, the interim analyses takes a long time to conduct and delay the identification of effective treatments. 
Short-term intermediate endpoints may help address this challenge by providing earlier information to support adaptive decision-making while longer-term outcomes continue to accrue. 
Nevertheless, their incorporation requires careful consideration of their predictive relevance, clinical interpretation, and implications for statistical validity. 
Our review therefore examined the existing literature on short term endpoints in adaptive designs, the extent to which these are implemented in practice and the potential opportunities for their use in platform trials with long-term primary outcomes.

The review of the methodological literature indicated progression from using short-term endpoints as an additional source of information for sequential testing towards increasingly flexible uses for adaptive decision-making. 
Across different adaptations, three characteristics can help to determine the usefulness of a short-term endpoint. 
First, it must be available sufficiently earlier than the primary endpoint to provide a meaningful temporal advantage. 
Second, it should contain information about the treatment effect that is relevant to the long-term clinical outcome. 
Third, the adaptive procedure must account appropriately for the statistical dependence between the short- and long-term outcomes and for the additional flexibility introduced by the adaptation.
Further, the methodological literature is not simply concerned with whether a short-term endpoint is a ``good'' surrogate. 
Rather, it considers whether the endpoint provides useful early information for a particular adaptive decision. 
The distinction is important because an endpoint may be sufficiently informative to improve an interim decision without satisfying the stronger criteria required for it to be considered a validated surrogate for the primary clinical outcome.
Therefore, the required predictive performance of a short term endpoint depends on the intended decision: an endpoint may be useful for interim futility assessment without meeting the requirements for a validated surrogate of long-term clinical benefit.

Overall, short-term endpoints provide a mechanism for reducing the temporal constraint imposed by long-term primary outcomes. 
Their incorporation into adaptive designs can enable earlier stopping, treatment dropping, treatment selection, sample-size modification, and response-adaptive randomisation. 
The central trade-off is between the timeliness of the short-term information and its predictive relevance to the long-term treatment effect. 
Methodological developments have therefore increasingly focused on exploiting early information while retaining the long-term endpoint as the definitive measure of clinical benefit and maintaining the statistical validity of the trial.
We observed similar patterns in methodology proposed in platform trial designs as well.
However, we anticipate that the statistical differences between using intermediate endpoints to inform treatment-arm discontinuation in MAMS and platform trials will be minimal, particularly in settings where control of the Type I error rate at the overall platform level is not a primary objective.

While various methodology exists to incorporate in trials with long-term outcomes, our review indicates it is rarely implemented in practice. 
Our review identified 78 MAMS platforms, predominantly in Phase II (28.2\%), cancer (38.5\%) and COVID-19 (32.1\%) research, with most receiving government, academic, or charity funding (76.9\%). 
Bayesian and frequentist approaches were both well represented, accounting for 46.2\% and 41.0\% of platforms, respectively. 
Long-term primary endpoints, defined as requiring more than 60 days of follow-up, were used in more than half of these MAMS platform trials (56.4\%). 
A natural cause is because a majority of these trial methods are implemented in an oncology setting where it usually takes a long time to observe treatment effect.
The median time to primary outcome availability was 90 days across the overall sample and 392 days among platforms with long-term primary endpoints, highlighting the potential temporal constraints imposed by long-term outcomes.

Despite these constraints, only about 18\% of these platforms with long-term primary endpoints explicitly reported using short-term endpoints, whereas more than 60\% did not use any short-term endpoint; information was unavailable for the remaining trials. 
Notably, more than 50\% of platform trials collected some earlier outcome data that could potentially have informed interim decisions. 
This discrepancy suggests that short-term information remains under-utilised in MAMS platform trials, despite its potential availability.
Note that, the definition of 60 days being long-term was arbitrary and whether this is 'long-term' largely depends on the recruitment rate as well.
For example a trial that recruits 20-30 participants per day (say, a Covid trial), even a 10 day period can be considered long term, whereas when a trial recruits 2 patients in 6 months, a year can be relatively shorter term.
However, the identification of earlier measurements does not establish that these are sufficiently predictive or clinically meaningful to support adaptation. 
The reason is unclear why these outcomes were not fully utilised in the trial and if utilised, the protocol did not mention the methodology explicitly.
Therefore, further methodological research and transparent reporting are needed to determine when short-term endpoints can reliably improve trial efficiency especially for adaptive platform trials, taking account of their predictive performance, the intended adaptive decision, and the statistical requirements for maintaining valid inference.


\section*{Acknowledgements}

JMSW and AM are funded by a NIHR Research Professorship (NIHR301614).

\printbibliography

\end{document}